\documentclass[journal]{IEEEtran}

\usepackage{amsmath,amssymb}
\usepackage{graphicx}
\usepackage{array,booktabs,tabularx,siunitx}
\usepackage{cite}
\usepackage[unicode,hidelinks]{hyperref}
\DeclareMathOperator{\col}{col}
\newcolumntype{Y}{>{\centering\arraybackslash}X}
\usepackage{placeins}

\makeatletter
\@ifundefined{Gread@transgroupfalse}{}{%
  \let\Gread@transgrouptrue\Gread@transgroupfalse
}
\makeatother

\ifdefined\pdfsuppressptexinfo\pdfsuppressptexinfo=15\fi
\begin{document}
\title{Coordinated Cross-Condition Dynamic Modeling \\ of Power Systems via Hierarchical Neural \\ Structured Differential Equations}
\author{Weicheng Liu, Mengkai Hu, Di Liu, Zhanhe Li,
  and Chao Lu, \IEEEmembership{Senior Member, IEEE}%
  \thanks{This work was supported by the National Natural Science Foundation of China under Grant 52407116.}%
  \thanks{Corresponding author: Di Liu.}%
  \thanks{Weicheng Liu, Mengkai Hu, Di Liu, and Chao Lu
  are with the Department of Electrical Engineering, Tsinghua University,
  Beijing 100084, China (e-mail: \href{mailto:kfliudi@mail.tsinghua.edu.cn}{kfliudi@mail.tsinghua.edu.cn}).}%
  \thanks{Zhanhe Li is with the Department of Electrical and Electronic
  Engineering and Research Centre for Grid Modernisation, The Hong Kong
  Polytechnic University, Hong Kong SAR, China.}%
}
\hypersetup{
  pdftitle={Coordinated Cross-Condition Dynamic Modeling of Power Systems via Hierarchical Neural Structured Differential Equations},
  pdfauthor={Weicheng Liu, Mengkai Hu, Di Liu, Zhanhe Li, and Chao Lu}
}
\maketitle

\begin{abstract}
Large fluctuations in renewable generation broaden the operating range of power systems, making it difficult to model nonlinear device responses and their changing electrical interactions across operating conditions. This paper proposes a hierarchical neural structured differential equation (HNSDE) framework for coordinated dynamic modeling across operating conditions. Neural functions describe state evolution and port power along physical pathways within each device. Coupling these functions through differentiable network power balance recasts joint calibration of the device models as learning a neural differential equation for the closed-loop system. Multistage local--global learning uses implicit electrical sensitivities to jointly calibrate a common set of neural device models against local records and grid trajectories across operating conditions. On a nine-bus prototype and a Guangdong grid model, mean normalized root-mean-square errors for electromechanical states are 0.917\% and 1.968\%, respectively. Port power root-mean-square errors are 83.6\% and 89.2\% lower than those of multi-event physics-based identification. On the Guangdong grid, HNSDE remains accurate under large shifts in generation and load, even when corridor power flow reverses. The resulting neural device models reproduce excitation limiting and match detailed physical models in independent closed-loop fault simulations of a synchronous generator and a converter.
\end{abstract}


\section{Introduction}

Accurate device models underpin power system time-domain simulation and stability analysis \cite{ref:1,ref:2}. The growing integration of renewable generation and power-electronic devices has broadened the range of operating conditions and increased the complexity of device dynamics and electrical interactions \cite{ref:1,ref:3,ref:4}. Modeling system dynamics across this range requires a common set of device models that capture the responses to diverse disturbances while accounting for electrical coupling throughout the grid.

Multi-event identification improves model accuracy across operating conditions by calibrating a common set of device parameters from complementary disturbance records \cite{ref:5,ref:9}. Solving the device and network equations together accounts for electrical interactions during calibration \cite{ref:2,ref:3,ref:5}. Ensemble Kalman filters enable joint parameter estimation \cite{ref:10}, sensitivity and identifiability analyses guide parameter selection \cite{ref:11,ref:12,ref:13,ref:14,ref:15,ref:16}, and Bayesian inference quantifies parameter uncertainty \cite{ref:17,ref:18}. Condition-dependent dynamic equivalents \cite{ref:6} and time-varying parameter estimation \cite{ref:7} further extend the operating range of these models. Joint calibration, however, presupposes a model structure that can represent device dynamics across the operating range. For complex systems, selecting, combining, and adapting device models to different operating conditions still requires extensive engineering judgment and repeated validation in grid simulations \cite{ref:4,ref:5,ref:6,ref:8}.

Neural networks offer greater flexibility in representing nonlinear dynamics across operating conditions and have been used to model renewable energy resources \cite{ref:21,ref:22,ref:24,ref:25,ref:26}, microgrids \cite{ref:23}, and active distribution networks \cite{ref:19}. Black-box models fitted to input--output data can capture complex nonlinear responses. Their internal variables, however, often lack a direct correspondence to electromagnetic, mechanical, and control states, making it difficult to explain how internal processes affect port power \cite{ref:6,ref:20}. Gray-box models improve interpretability by incorporating prior knowledge of device structures and controls \cite{ref:8}. To account for electrical interactions, researchers have integrated neural and physics-based models in dynamic simulations \cite{ref:20,ref:27,ref:28} and incorporated two-way interactions between internal and external systems into the training of external grid equivalents \cite{ref:29}. These studies focus primarily on modeling individual devices or regions and make limited use of grid-wide responses across operating conditions to calibrate interacting device models jointly.

Modeling across a wide operating range requires capturing both internal device dynamics and electrical interactions among devices. Physics-based identification can account for network coupling during joint parameter calibration, but prescribed model structures limit the nonlinear dynamics it can capture. Neural networks offer greater flexibility, yet most studies focus on individual devices or regional equivalents. A mechanism for jointly calibrating neural device models against grid-wide responses across operating conditions is still lacking. The challenge in cross-condition modeling is to represent nonlinear device dynamics in physically interpretable models and to calibrate them jointly from grid responses across operating conditions.

\begin{figure*}[!t]
  \centering
  \includegraphics[width=.97\textwidth]{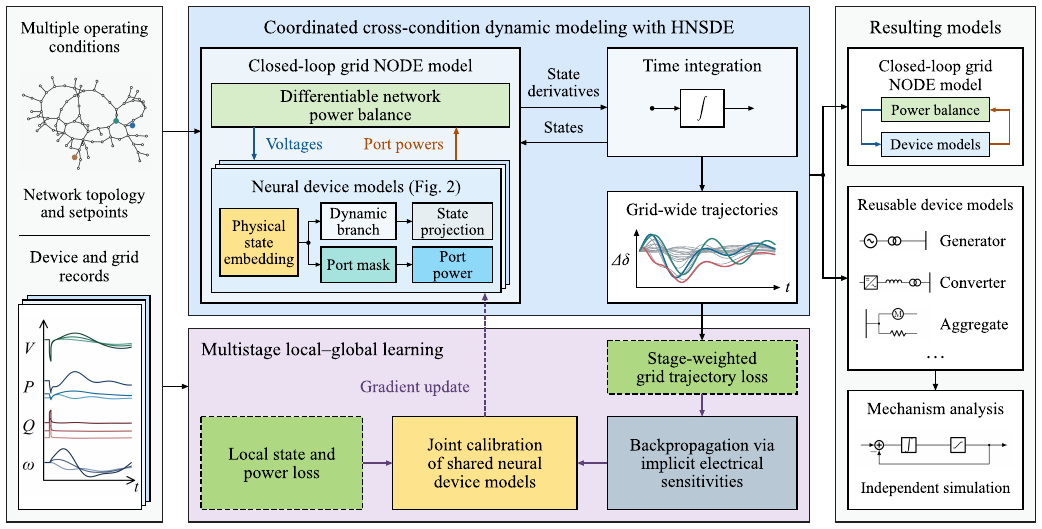}
  \caption{Coordinated cross-condition dynamic modeling with HNSDE and use of the resulting models in physical analysis and simulation. NODE denotes a neural ordinary differential equation.}
  \label{fig:1}
\end{figure*}

We propose a hierarchical neural structured differential equation (HNSDE) approach to coordinated dynamic modeling across operating conditions. We formulate joint calibration of the device models as learning a neural differential equation for the closed-loop power system (Fig.~\ref{fig:1}). Neural functions describe state evolution and port power according to the physical dependencies within each device. Analytical network power balance equations couple the neural device models into a unified system of neural differential equations. The devices jointly determine the grid response, and implicit electrical sensitivities allow gradients of grid trajectory losses to propagate back to the neural network parameters of each device. Joint learning from local records and grid responses across operating conditions yields both a closed-loop neural differential model of the grid and neural device models for independent use in physics-based simulations. \mbox{The main contributions are as follows.}

\begin{enumerate}
\item For coordinated dynamic modeling across operating conditions, we develop a neural differential model with an explicit mapping between neural and physical states. Physical subspace embeddings associate the model states with electromagnetic, mechanical, and control variables. For each device, the same dynamic and port neural functions describe nonlinear state evolution and instantaneous power exchange across operating conditions. Their physical dependencies capture how control actions affect port power through internal state evolution.

\item To jointly calibrate device models under network coupling, we develop a closed-loop neural differential model based on differentiable network power balance. The network equations couple heterogeneous device dynamics in forward simulation. During backpropagation, implicit electrical sensitivities capture how each device influences the grid response as operating conditions change. This enables joint calibration of device dynamics and port characteristics from grid-wide trajectories.

\item To reproduce both local device responses and closed-loop grid dynamics accurately, we develop a multistage local--global learning method. Local responses constrain device nonlinearities and port characteristics, while grid trajectories constrain interactions across operating conditions. We progressively combine these constraints to calibrate the same set of neural device models, mitigating conflicts between local and grid-level supervision and thereby improving closed-loop accuracy and training efficiency.
\end{enumerate}

Section~\ref{sec:problem} formulates the modeling problem,
Sections~\ref{sec:model} and~\ref{sec:training} present the proposed model and
coordinated learning method, Section~\ref{sec:cases} reports the case studies,
and Section~\ref{sec:conclusion} concludes the paper.

\section{Coordinated Cross-Condition Dynamic Modeling}
\label{sec:problem}
Coordinated cross-condition dynamic modeling seeks a common set of device models from disturbance records at different operating points. Each recorded response reflects both the nonlinear dynamics of individual devices and their electrical interactions. Let \(X\) denote physical device states, \(U\) bus voltages, \(r\) operating inputs, and \(Y\) the network admittance matrix. In the differential--algebraic model~\cite{ref:1,ref:3}, \(F\) describes device dynamics and \(G=0\) expresses network power balance:
\begin{equation}
  \label{eq:1}
  \dot X = F(X,U,r),\qquad 0 = G(X,U,r;Y).
\end{equation}
The differential states in \(X\) describe electromagnetic, mechanical, and control processes. The algebraic variables in \(U\) are bus-voltage magnitudes and angles relative to a common reference. Given \(X\) and the operating inputs \(r\), including control references, network balance determines the terminal voltages driving the devices. The active and reactive port powers \(S\) depend on these voltages and the device states and in turn enter the network balance.

For record \(d\), the condition \(c_d=\{X_{0,d},r_d(t),Y_d(t)\}\) specifies the initial state, the operating inputs, and the network configuration over time. Faults and switching can change \(Y_d(t)\) at event times. Let a superscript \(*\) on a trajectory denote a recorded value. Sampling the states, voltages, and powers at times \(t_k\) gives the record \(\mathcal D_d\) and the set of records \(\mathcal D\):
\begin{equation}
  \label{eq:2}
  \begin{aligned}
    \mathcal D_d &=
      \{X_d^*(t_k),U_d^*(t_k),S_d^*(t_k);c_d\}_{k=0}^{N_d},\\
    \mathcal D &= \{\mathcal D_d\}_{d=1}^{D}.
  \end{aligned}
\end{equation}
Each record contains \(N_d+1\) samples, and \(D\) is the number of operating conditions. Variations in the initial states, operating inputs, and network conditions expose the same device to different excitations. Its state and power records thus provide information on its nonlinear characteristics across operating regions.

Let \(W\) collect the parameters of all device models. Under condition \(c_d\), the model generates trajectories \(\hat{\mathcal T}_d(W)=\{\hat X_d,\hat U_d,\hat S_d\}\), where hats denote modeled quantities. For a given model structure, parameter identification seeks a common set \(W\) that minimizes the weighted discrepancies between the modeled and recorded trajectories across conditions \cite{ref:5}.

In a neural ordinary differential equation, a neural function \(f_\theta\) represents device dynamics, and its parameters \(\theta\) are identified by fitting response trajectories \cite{ref:20,ref:27}. Modeling errors in one device can affect the responses of others through electrical coupling. Although the records reflect these interactions, fitting each device separately under prescribed excitation excludes the response errors of other devices from its calibration. Jointly calibrating the device models against grid-wide trajectories across operating conditions requires explicit modeling of electrical coupling during learning.

\section{Coordinated Dynamic Modeling With HNSDE}
\label{sec:model}
At the device level, HNSDE maps neural states explicitly to physical variables and constructs separate neural functions for state evolution and port power according to their physical dependencies. At the system level, differentiable network power balance couples these device models into a closed-loop neural differential model. The implicit sensitivities of the network equations propagate gradients of grid-wide trajectory losses to each device. Grid responses across operating conditions thus jointly constrain both neural functions.

\subsection{Device Neural Differential Model With an Explicit\texorpdfstring{\protect\newline}{ }Mapping Between Neural and Physical States}
To make the internal dynamics of each modeled device accessible for analysis, we construct an explicit mapping between neural states and electromagnetic, mechanical, and control variables. For device \(i\), let \(x_i\in\mathbb R^{n_i}\) denote the physical states of dimension \(n_i\), \(u_i=[V_i,\vartheta_i]^{\mathsf T}\) the terminal voltage in magnitude and angle, \(r_i\) the operating references, and \(s_i=[P_i,Q_i]^{\mathsf T}\) the active and reactive port powers.

A fixed embedding \(E_i\) maps \(x_i\) to a state \(\overline x_i\) in a common space for devices of different orders. A tilde denotes input features relative to the local phase reference. Let \(\theta_i\) and \(\phi_i\) parameterize the dynamic and port functions, respectively. With a state projector \(M_i\) and a port feature selector \(C_i\), the two functions take the form
\begin{equation}
  \label{eq:3}
  \begin{aligned}
    \dot{\overline{x}}_i
      &= M_i f_{\theta_i}(\widetilde{\overline{x}}_i,\tilde u_i,r_i),\\
    s_i &= g_{\phi_i}(C_i\widetilde{\overline{x}}_i,\tilde u_i).
  \end{aligned}
\end{equation}
The dynamic function \(f_{\theta_i}\) acts on the embedded relative state features \(\widetilde{\overline{x}}_i\), the relative terminal voltage \(\tilde u_i\), and \(r_i\). The projector \(M_i\) confines the derivative to the subspace representing device \(i\), so the entire integrated trajectory can be mapped back to its physical coordinates.

The port function \(g_{\phi_i}\) evaluates instantaneous power from the features selected by \(C_i\) and the relative terminal voltage \(\tilde u_i\). The two functions share a physical state representation but can depend on different components of that state.

\begin{figure}[!t]
  \centering
  \includegraphics[width=\columnwidth]{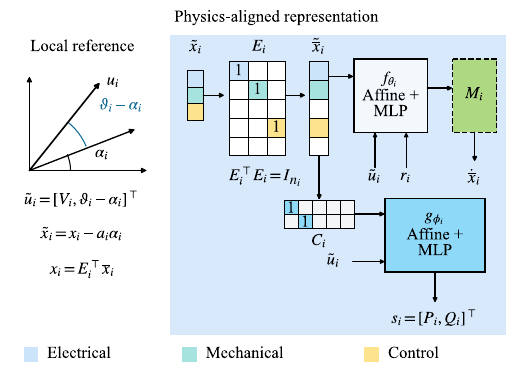}
  \caption{Physics-aligned neural device representation, showing local
    phase referencing and the \(E_i\), \(M_i\), and \(C_i\) operators
    structuring the dynamic and port mappings.
    MLP denotes a multilayer perceptron.}
  \label{fig:2}
\end{figure}

As illustrated in Fig.~\ref{fig:2}, each function combines an affine branch with a nonlinear multilayer perceptron. The affine branch represents the baseline response, while the nonlinear branch captures state- and voltage-dependent variations across operating regions.

We construct \(C_i\) from the physical paths through which internal states affect power exchange in each type of device. At a given terminal voltage, only the states that directly determine instantaneous power enter the port function. The remaining states influence subsequent power exchange through the dynamic function. In a synchronous machine, for example, internal voltages, relative angles, and terminal voltage determine port power. Excitation and governor actions affect power through the electrical and mechanical states, respectively. In a current-controlled converter, output current and terminal voltage determine port power, while the outer loops act through the current dynamics.

This structure allows internal state and port power records to constrain different parts of the same control process. During excitation limiting, for instance, the excitation trajectory indicates when the limiter engages and releases, while the power trajectory captures the effect of this action on the terminal response through the electromagnetic dynamics.

To make the input features independent of the grid angle reference, we choose a local angle \(\alpha_i\), such as the rotor angle of a synchronous machine. The vector \(a_i\) has unit entries for angular states and zeros elsewhere, and \(b=[0,1]^{\mathsf T}\) selects the terminal-voltage angle. The transformations between relative features and physical variables are
\begin{equation}
  \label{eq:4}
  \begin{alignedat}{2}
    \tilde x_i &= x_i-a_i\alpha_i, &\qquad \tilde u_i &= u_i-b\alpha_i,\\
    x_i &= \tilde x_i+a_i\alpha_i, & u_i &= \tilde u_i+b\alpha_i.
  \end{alignedat}
\end{equation}
Devices already expressed in terminal-voltage-oriented coordinates use their relative features directly. The local transformation applies only to the inputs of the neural functions. State integration and network coupling use the common grid reference.

The embedding \(E_i\in\mathbb R^{m\times n_i}\) maps both the physical state and its relative features to the common dimension \(m\). Its columns are orthonormal, giving the embeddings and projector used in \eqref{eq:3}:
\begin{equation}
  \label{eq:5}
  \begin{alignedat}{2}
    \overline{x}_i &= E_ix_i, &\qquad
    \widetilde{\overline{x}}_i &= E_i\tilde x_i,\\
    E_i^{\mathsf T}E_i &= I_{n_i}, & M_i &= E_iE_i^{\mathsf T}.
  \end{alignedat}
\end{equation}
Here, \(I_{n_i}\) denotes the identity on the native state space. The embedding in \eqref{eq:5} gives the physical state \(x_i=E_i^{\mathsf T}\overline x_i\) at each point along the trajectory of \eqref{eq:3}. This explicit mapping relates the internal dynamics of the neural model to electromagnetic, mechanical, and control processes, allowing the effects of control actions on port power to be traced through the device states. Together with the voltage--power relation of the port function, the mapping establishes state and electrical interfaces compatible with physics-based models. Each calibrated neural device model can thus be used independently in conventional time-domain simulations.

\subsection{Closed-Loop Neural Differential Model\texorpdfstring{\protect\newline}{ }Based on Differentiable Network Power Balance}
The analytical network equations couple the neural device models through their electrical interfaces. In the common phase reference, let \(V\) and \(\vartheta\) collect the bus-voltage magnitudes and angles in \(U\). The complex voltage vector is \(v=V\odot\exp(\mathrm{j}\vartheta)\), where \(\odot\) denotes elementwise multiplication and \(\mathrm{j}\) is the imaginary unit. The active and reactive injections into the network are
\begin{equation}
  \label{eq:6}
  H_Y(U) =
    \col\bigl(\operatorname{Re}\{v\odot(Yv)^*\},
              \operatorname{Im}\{v\odot(Yv)^*\}\bigr).
\end{equation}
Here, \(\col\) denotes vertical concatenation and \((Yv)^*\) is the conjugate of the bus-current vector. Aggregating the device powers and the known static injections at each bus gives the network power balance
\begin{equation}
  \label{eq:7}
  \begin{aligned}
    R_\Phi(U,X;r,Y) &= \mathcal A S_\Phi(X,U)\\
                   &\quad {}+S_{\mathrm{st}}(U,r)-H_Y(U)=0.
  \end{aligned}
\end{equation}
Let \(X=\col_i(x_i)\) and let \(\Phi=\{\phi_i\}\) collect the port parameters. The incidence matrix \(\mathcal A\) aggregates device powers \(S_\Phi(X,U)=\col_i(s_i)\) at their respective buses, and \(S_{\mathrm{st}}(U,r)\) denotes the specified static injections. Devices connected to the same bus have distinct states and port functions but share the unknown bus voltage. A change in one port characteristic can therefore alter the voltage excitation of other devices through the balance residual \(R_\Phi\).

For given \(X\), \(r\), and \(Y\), the port and network relations must hold at the same voltage. Fix the phase reference and consider a solution of \eqref{eq:7} at which the voltage Jacobian \(R_U=\partial R_\Phi/\partial U\) is nonsingular. The implicit function theorem then gives a local voltage map \(\Gamma_\Phi\) satisfying
\begin{equation}
  \label{eq:8}
  \begin{aligned}
    &U = \Gamma_\Phi(X;r,Y),\\
    &R_\Phi\bigl(\Gamma_\Phi(X;r,Y),X;r,Y\bigr)=0.
  \end{aligned}
\end{equation}
Let \(\Theta=\{\theta_i\}\) collect the dynamic parameters. Stacking the device derivatives from \eqref{eq:3} in their native coordinates gives \(F_\Theta\). With \(W=\{\Theta,\Phi\}\), substituting \eqref{eq:8} into these dynamics defines the closed-loop vector field \(\mathcal F_W\):
\begin{equation}
  \label{eq:9}
  \dot X = \mathcal F_W(X;r,Y)
         = F_\Theta\bigl(X,\Gamma_\Phi(X;r,Y),r\bigr).
\end{equation}
Under condition \(c_d\), integration of \eqref{eq:9} starts from \(X_{0,d}\) at \(t_0\). Evaluating \(\Gamma_\Phi\) and \(S_\Phi\) along the integrated trajectory gives the voltages and powers corresponding to the predicted states. The resulting trajectories correspond to the quantities recorded in \eqref{eq:2}:
\begin{equation}
  \label{eq:10}
  \begin{aligned}
    \hat X_d(t) &= X_{0,d}+\int_{t_0}^t
      \mathcal F_W\bigl(\hat X_d(\tau);r_d(\tau),Y_d(\tau)\bigr)
      \,\mathrm d\tau,\\
    \hat U_d(t) &= \Gamma_\Phi\bigl(\hat X_d(t);r_d(t),Y_d(t)\bigr),\\
    \hat S_d(t) &= S_\Phi\bigl(\hat X_d(t),\hat U_d(t)\bigr).
  \end{aligned}
\end{equation}
In \eqref{eq:10}, the initial state \(X_{0,d}\), operating inputs \(r_d\), and admittance \(Y_d\) specify the conditions under which the closed-loop response evolves. Each device has its own dynamic and port parameters, which it shares across operating conditions. Learning \(W\) in the closed-loop neural differential model thus jointly calibrates the dynamic and port functions of all devices against grid-wide trajectories across operating conditions.

\section{Multistage Local--Global Learning \mbox{Across Operating Conditions}}
\label{sec:training}
\begin{figure}[!t]
  \centering
  \includegraphics[width=\columnwidth]{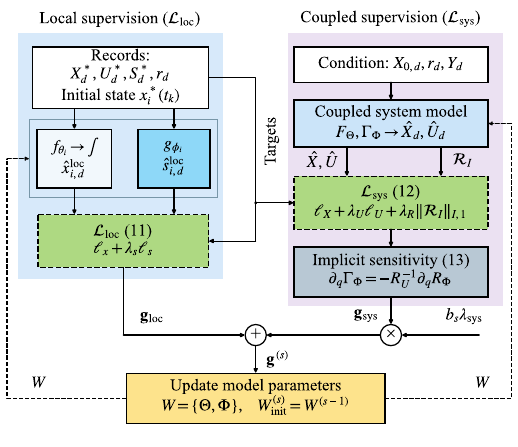}
  \caption{Multistage local--global learning. Gradients of the grid trajectory loss propagate through implicit electrical sensitivities and combine with local gradients to calibrate the device models.}
  \label{fig:3}
\end{figure}

Multistage local--global learning combines local device responses and closed-loop grid trajectories to calibrate the same set of neural parameters \(W\) (Fig.~\ref{fig:3}). Local supervision uses state and power records under different excitations to constrain the dynamics and port characteristics of each device. Global supervision accounts for interactions among devices by jointly calibrating their models against the system response they produce through the network.

\subsection{Local--Global Modeling Objectives Across Conditions}
Local supervision constrains the same neural functions over different operating regions of each device. For device \(i\) in record \(d\), the local state trajectory \(\hat x_{i,d}^{\mathrm{loc}}\) starts at the initial state of the training window and evolves under the recorded terminal voltage and operating inputs. To assess the port function separately, we evaluate \(\hat s_{i,d}^{\mathrm{loc}}\) at the recorded state and voltage. Comparison with \(x_{i,d}^*\) and \(s_{i,d}^*\) gives the local loss
\begin{equation}
  \label{eq:11}
  \begin{aligned}
    \mathcal L_{\mathrm{loc}}
      &= \mathbb E_{\mathcal D,i}\bigl[\ell_x(\hat x_{i,d}^{\mathrm{loc}},x_{i,d}^*)\\
      &\qquad {}+\lambda_s\ell_s(\hat s_{i,d}^{\mathrm{loc}},s_{i,d}^*)\bigr].
  \end{aligned}
\end{equation}
The expectation \(\mathbb E_{\mathcal D,i}\) averages over records and devices with the prescribed condition weights. The state error \(\ell_x\) and port error \(\ell_s\) aggregate the discrepancies over valid variables and time, using fixed physical scales obtained from the training records. The coefficient \(\lambda_s\) weights the port error relative to the state error. Evaluating the port loss at the recorded state prevents local integration error from being counted as an error in the instantaneous power relation. The dynamic loss is evaluated along an integrated trajectory so that errors in the state derivatives affect subsequent samples.

Global supervision uses the closed-loop state and voltage trajectories \(\hat X_d,\hat U_d\) in \eqref{eq:10} to account for the influence of each device on the coupled system response. Allowing for a current mismatch after a finite number of electrical iterations, the system loss takes the general form
\begin{equation}
  \label{eq:12}
  \begin{aligned}
    \mathcal L_{\mathrm{sys}}
      &= \mathbb E_{\mathcal D}\bigl[\ell_X(\hat X_d,X_d^*)
          + \lambda_U\ell_U(\hat U_d,U_d^*)\\
      &\qquad {}+\lambda_R\|\mathcal R_I(\hat U_d,\hat X_d;c_d)\|_{I,1}\bigr].
  \end{aligned}
\end{equation}
Here, \(\mathbb E_{\mathcal D}\) averages over conditions. The functions \(\ell_X\) and \(\ell_U\) measure normalized state and voltage errors, with \(\lambda_U\) weighting the voltage error. Dividing the conjugate of each complex power mismatch in \eqref{eq:7} by the conjugate bus voltage gives the current residual \(\mathcal R_I\). The norm \(\|\cdot\|_{I,1}\) averages absolute residuals normalized by fixed current scales, and \(\lambda_R\) weights the residual term. This weight is zero when the residual is used only to monitor convergence. The residual measures how closely the network equations are satisfied. Even at exact power balance, errors in the learned ports can shift the closed-loop response away from the recorded trajectories.

Calibrating individual devices from system trajectories requires the sensitivity of the grid response to device states and port parameters. Let \(q\) denote either \(X\) or \(\Phi\). At a local solution of \eqref{eq:7}, implicit differentiation of the balance relation in \eqref{eq:8} gives
\begin{equation}
  \label{eq:13}
  \frac{\partial\Gamma_\Phi}{\partial q}
    = -R_U^{-1}\frac{\partial R_\Phi}{\partial q},
  \qquad q\in\{X,\Phi\}.
\end{equation}
The partial derivative on the right of \eqref{eq:13} is evaluated at fixed voltage. For \(q=\Phi\), the operator \(-R_U^{-1}\) maps a change in injection caused by a port parameter perturbation to voltage changes throughout the grid. Voltage trajectories at other buses can therefore help calibrate the parameters of that port. For \(q=X\), \eqref{eq:13} describes the electrical feedback induced by changes in device states. This feedback and the internal device dynamics jointly determine how state perturbations propagate along the closed-loop trajectory.

Equation~\eqref{eq:13} describes sensitivities at electrical balance. For a finite number of iterations, the voltage sensitivities can be evaluated by differentiating through the accepted corrections. Backpropagation along \eqref{eq:9} carries gradients of the system loss to the dynamic parameters \(\Theta\) and port parameters \(\Phi\) of individual devices. As the electrical sensitivities vary with the operating point and network conditions, records from different conditions jointly constrain each neural device model under distinct electrical interactions.

\subsection{Multistage Coordinated Learning}
Early in training, local fitting errors can repeatedly affect system trajectories through electrical feedback and time integration. The resulting global gradients may differ substantially in scale from the local gradients. To limit the effect of this disparity on the initial calibration, multistage coordinated learning progressively increases the weight of grid-wide trajectories while maintaining local supervision.

For a common set of parameters \(W\), the joint calibration objective combines \eqref{eq:11} and \eqref{eq:12} as
\begin{equation}
  \label{eq:14}
  \mathcal L(W)=\mathcal L_{\mathrm{loc}}
                +\lambda_{\mathrm{sys}}\mathcal L_{\mathrm{sys}}.
\end{equation}
The coefficient \(\lambda_{\mathrm{sys}}\) sets the relative weight of system trajectories in the final objective. During training, a separate stage coefficient controls how much of this weight is applied.

Denote the two gradients by \(\mathbf g_k=\nabla_W\mathcal L_k\), \(k\in\{\mathrm{loc},\mathrm{sys}\}\). At stage \(s\), the coefficient \(b_s\) scales only the system contribution to the combined gradient \(\mathbf g^{(s)}\):
\begin{equation}
  \label{eq:15}
  \mathbf g^{(s)}=\mathbf g_{\mathrm{loc}}
    +b_s\lambda_{\mathrm{sys}}\mathbf g_{\mathrm{sys}}.
\end{equation}
For \(N_{\mathrm{stg}}\) stages, we set \(0=b_1\leq\cdots\leq b_{N_{\mathrm{stg}}}=1\). The first stage calibrates the dynamic and port functions from local records. Each subsequent stage starts from the preceding parameters, \(W_{\mathrm{init}}^{(s)}=W^{(s-1)}\), and increases the weight of the grid-wide trajectories. At the final stage, \eqref{eq:15} recovers the full gradient of \eqref{eq:14}. Local responses thus continue to constrain individual devices as grid-wide supervision increases, with the same final objective as in direct joint optimization.

Physical normalization scales remain fixed across stages and operating conditions. State, voltage, and power errors on independent validation trajectories guide the choice of loss weights and final model parameters.

\section{Case Studies}
\label{sec:cases}

We examine whether the device models jointly calibrated across operating conditions reproduce both grid-wide dynamics and internal nonlinear processes. We also evaluate their use in independent closed-loop simulations and the effect of multistage local--global learning. Table~\ref{tab:I} lists the devices and physical states of the modified nine-bus prototype and the 83-bus, 500-kV Guangdong grid model.

\begin{table}[!t]
  \centering
  \caption{Test Systems and Device Composition}
  \label{tab:I}
  \footnotesize
  \begin{tabularx}{\linewidth}{@{}>{\raggedright\arraybackslash}p{119pt}YY@{}}
    \toprule
    {Item} & {Nine-bus} & {Guangdong}\\
    \midrule
    Buses                          & 9  & 83\\
    Synchronous units and controls & 2  & 19\\
    Converters and controls        & 1  & 1\\
    Induction motors               & 0  & 6\\
    Active physical states         & 34 & 356\\
    \bottomrule
  \end{tabularx}
\end{table}

\begin{figure*}[!t]
  \centering
  \includegraphics[width=\textwidth]{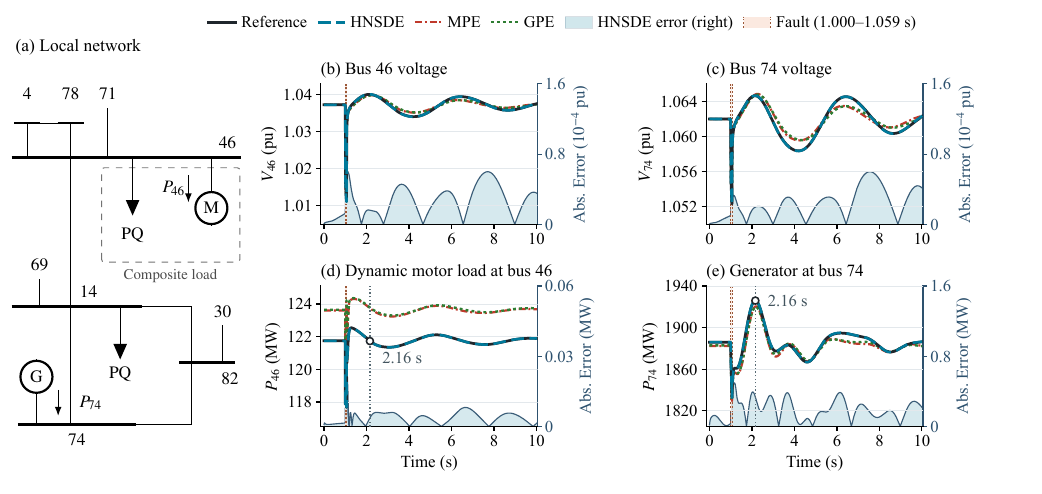}
  \caption{Coupled responses to a fault at bus~24 in the Guangdong grid. (a) Local network. Panels (b) and (c) show the voltages at buses~46 and 74. Panels (d) and (e) show motor demand \(P_{46}\) and generator output \(P_{74}\), respectively. Circles mark both powers at the first-swing peak of generator output.}
  \label{fig:4}
\end{figure*}

Reference trajectories are generated via detailed physical simulations in ANDES \cite{ref:30} across varied source--load conditions, fault events, and supplemental state perturbations. On the prototype and Guangdong systems, HNSDE and both neural baselines share 206 and 226 training records and are evaluated on 18 and 12 held-out faults, respectively. Trajectories from the same event remain in one subset, and all compared methods select models or parameters by independent validation error.

Each dynamic and port function combines an affine term with a neural network. We fit the affine terms by least squares and hold them fixed during neural network training. Each network has two hidden layers of 32 units each and uses sigmoid linear unit (SiLU) activations. Multistage local--global learning (Section~\ref{sec:training}) uses normalized \(L_1\) losses. We train HNSDE on an NVIDIA A800 graphics processing unit (GPU) and report the cumulative time spent on parameter optimization. In the grid-wide tests, HNSDE generates state, voltage, and power trajectories from the initial state with the device parameters fixed.

The physics-based benchmarks use synchronous-machine and network equations, SEXS exciter models, PVD1 converter models with current limiting and voltage regulation, and capacity-scaled induction motors \cite{ref:3,ref:31}. Multi-event parameter estimation (MPE) \cite{ref:5} fits one parameter set across conditions. Grouped parameter estimation (GPE) fits a separate set in each generation and load range. Both use local responses driven by recorded voltages and coupled voltage and power trajectories.

The graphical deep operator network (\mbox{G-DeepONet}) \cite{ref:32} and the graph neural network coupled with a Fourier neural operator (\mbox{GNN--FNO}) \cite{ref:33} predict responses directly from the initial state, operating conditions, events, and network settings. Both predict generator angles and speeds. Neither provides bus-voltage magnitudes, port powers, or internal control variables. We therefore compare electromechanical responses using relative rotor angles and speeds of the same generators.

We evaluate state trajectories using the normalized root-mean-square error (NRMSE) \cite{ref:metric}. For state \(y\), let \(\hat y(t_k)\) and \(y^*(t_k)\) denote the model output and reference value at time \(t_k\). The error over a complete trajectory is
\begin{equation}
  \label{eq:16}
  \epsilon_y = \frac{100}{s_y}
    \sqrt{\frac{1}{N_t}\sum_{k=0}^{N_t-1}
      \bigl(\hat y(t_k)-y^*(t_k)\bigr)^2} \quad (\%).
\end{equation}
Here, \(N_t\) is the number of output samples, and \(s_y\) is a fixed scale based on the standard deviation of \(y\) in the training records. Rotor-angle errors are referenced to the generators at bus~1 in the prototype and bus~22 in the Guangdong grid.

\begin{table*}[!t]
  \centering
  \caption{Modeling Errors on Test Cases}
  \label{tab:II}
  \footnotesize
  \sisetup{mode=text,reset-text-series=false}
  \begin{tabular*}{\textwidth}{@{\extracolsep{\fill}} l
      S[table-format=3.3] S[table-format=1.2e-1] S[table-format=1.2e-1]
      S[table-format=2.3] S[table-format=1.2e-1] S[table-format=1.2e-1] @{}}
    \toprule
    & \multicolumn{3}{c}{{Nine-bus}}
    & \multicolumn{3}{c}{{Guangdong}}\\
    \cmidrule(lr){2-4}\cmidrule(l){5-7}
    {Method} &
    {\shortstack{{Electromech.}\\{NRMSE (\%)}}} &
    {\shortstack{{V RMSE}\\{(pu)}}} &
    {\shortstack{{P/Q RMSE}\\{(pu)}}} &
    {\shortstack{{Electromech.}\\{NRMSE (\%)}}} &
    {\shortstack{{V RMSE}\\{(pu)}}} &
    {\shortstack{{P/Q RMSE}\\{(pu)}}}\\
    \midrule
    MPE        & 20.179  & 2.31e-3     & 5.96e-3
               & 10.806  & 4.62e-4     & 2.43e-2\\
    GPE        & 18.790  & 2.10e-3     & 5.56e-3
               & 11.384  & 4.44e-4     & 2.30e-2\\
    \mbox{G-DeepONet} & 127.813 & {\(\times\)} & {\(\times\)}
               & 20.939  & {\(\times\)} & {\(\times\)}\\
    \mbox{GNN--FNO}   & 281.684 & {\(\times\)} & {\(\times\)}
               & 41.099  & {\(\times\)} & {\(\times\)}\\
    HNSDE   & \bfseries 0.917 & \bfseries 1.97e-4 & \bfseries 9.80e-4
               & \bfseries 1.968 & \bfseries 3.54e-5 & \bfseries 2.62e-3\\
    \bottomrule
  \end{tabular*}
  \par\smallskip
  \begin{minipage}{\linewidth}
    HNSDE, MPE, and GPE start at clearing. Direct predictors use prefault states and event and network settings. Errors over 20~s after clearing are averaged equally within each system (18 prototype and 12 Guangdong test faults). Electromechanical errors cover relative angles and speeds of the same generators. \(\times\) denotes an unavailable output.
  \end{minipage}
\end{table*}

We aggregate the per-variable NRMSEs by their root mean square over all states or the shared electromechanical states. In Table~\ref{tab:II}, we report the root-mean-square error (RMSE) of terminal voltage and port power in per unit (pu), with a 100-MVA power base. We compute errors over the 20~s after clearing and average them across events. HNSDE, MPE, and GPE start at clearing, whereas the two direct predictors use prefault states and event and network settings.

\begin{figure}[!t]
  \centering
  \includegraphics[width=\columnwidth]{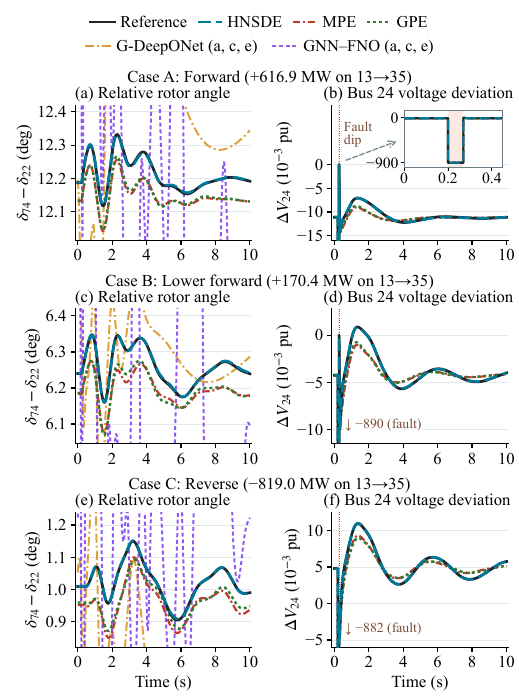}
  \caption{Relative rotor angles and voltage deviations for three operating conditions on corridor~\mbox{13--35}. Positive flow is from bus~13 to bus~35. \(\Delta V_{24}\) is measured relative to the reference voltage immediately after clearing. Out-of-range baseline segments are omitted.}
  \label{fig:5}
\end{figure}

\subsection{Modeling Accuracy Across Operating Conditions\texorpdfstring{\protect\newline}{ }and Coupled Device Responses}

Table~\ref{tab:II} compares modeling accuracy on held-out faults. With one set of device models across operating conditions in each grid, HNSDE achieves electromechanical NRMSEs of 0.917\% on the prototype and 1.968\% on the Guangdong grid. Port P/Q RMSEs fall by 83.6\% and 89.2\%, respectively, relative to MPE. Calibrating separate parameter sets for different operating ranges gives GPE more flexibility than MPE, but both retain prescribed device equations that limit the range of nonlinear port characteristics they can represent. The resulting port-power errors feed back through the network and amplify errors in electromechanical swings. The two direct neural predictors can represent nonlinearities but do not enforce closed-loop power balance between port injections and bus voltages. Both exhibit substantial electromechanical errors. By modeling and calibrating device dynamics and nonlinear port characteristics jointly under network power balance, HNSDE accurately reproduces port powers, bus voltages, and electromechanical states across operating conditions.

\begin{figure}[!t]
  \centering
  \includegraphics[width=\columnwidth]{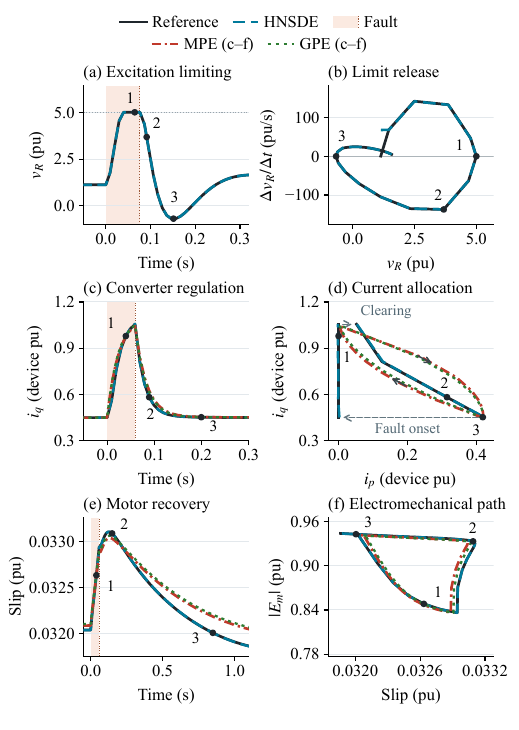}
  \caption{Time responses (left) and state trajectories (right) for excitation limiting, converter current regulation, and motor recovery, from top to bottom. Within each row, matching numbers indicate the same instant. All models start from the prefault steady state. Time is measured from fault inception.}
  \label{fig:6}
\end{figure}

To assess how accurately the models capture coupled device responses, we compare modeled and reference trajectories of voltage and active power at buses~46 and 74 of the Guangdong grid following a fault at bus~24 (Fig.~\ref{fig:4}). The two buses are connected through bus~14. At bus~46, an induction motor operates in parallel with a static PQ load. The plotted active power is the power drawn by the motor. The bus-74 generator output reaches its first-swing peak 1.16~s after fault inception (2.16~s in the figure). At this instant, MPE overestimates motor demand by 2.01~MW and underestimates generator output by 5.65~MW. The GPE errors have the same signs. Errors in the simplified models of device dynamics and port characteristics propagate through the network, limiting power accuracy at both terminals. For HNSDE, the absolute errors are \(\text{3.71}\,\mathord{\times}\,\text{10}^{-\text{3}}\) and 0.34~MW. HNSDE also tracks voltage and power recovery at both buses. During joint calibration, state and voltage errors at multiple buses constrain the dynamic and port functions of both devices through \mbox{implicit electrical sensitivities}. The~calibrated~models~thus accurately capture the coupled response of the motor and generator to the same disturbance.

Large shifts in generation and load change device operating points and electrical interactions. To test the models across operating conditions, we compare three operating points on corridor~\mbox{13--35} in the Guangdong grid (Fig.~\ref{fig:5}). Forward transfer falls from \(+616.9\)~MW under light load (A) to \(+170.4\)~MW with increased renewable generation (B). Under heavy load, the flow reverses to \(-819.0\)~MW (C). The faults start at 0.20~s and last 70, 73, and 70~ms, respectively. The simulations start from the prefault steady state of each case. HNSDE keeps the device parameters fixed across all three cases.

\begin{figure*}[!t]
  \centering
  \includegraphics[width=.90\textwidth]{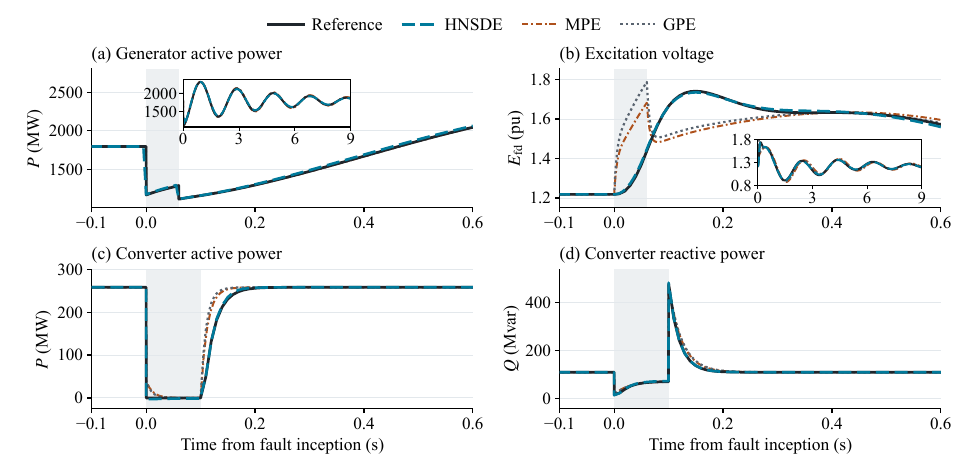}
  \caption{Closed-loop fault responses of the device models in independent systems. Panels (a) and (b) show the generator, and (c) and (d) show the converter. Shading marks the fault. Insets in (a) and (b) show the 0--9~s post-fault recovery.}
  \label{fig:7}
\end{figure*}

From forward transfer to heavy reverse flow, MPE and GPE follow the overall voltage recovery at bus~24. The prescribed device equations limit adaptation to large shifts in equilibrium, leading to errors in both the equilibrium value and the oscillations of the relative rotor angle between generators at buses~74 and 22. Neither direct predictor enforces power balance at the new operating points, and both distort the rotor-angle swings. In HNSDE, neural functions represent device nonlinearities, while network power balance determines how the devices interact at each operating point. The resulting models thus reproduce successive rotor-angle swings and the initial voltage recovery and subsequent oscillations even after flow reversal.

\subsection{Physical Fidelity and Independent Simulation\texorpdfstring{\protect\newline}{ }of the Calibrated Device Models}

To examine the internal processes underlying these grid responses, we compare time histories and trajectories in physical state space for generator excitation limiting, converter current regulation, and induction motor recovery in the original grid (Fig.~\ref{fig:6}).

During the fault at bus~37 of the Guangdong grid, the excitation regulator output \(v_R\) of the generator at bus~22 reaches its 5~pu upper limit (Fig.~\ref{fig:6}(a)). Its rate of change remains near zero at the limit, turns sharply negative upon release, and then recovers (Fig.~\ref{fig:6}(b)). The simplified exciters in MPE and GPE lack the internal state \(v_R\). By explicitly mapping a neural state to \(v_R\), HNSDE reproduces both the plateau and the state--rate trajectory during recovery.

For a 59.10-ms fault at bus~24, Fig.~\ref{fig:6}(c)--(f) shows current redistribution in the local converter and recovery of the induction motor at bus~17. The prescribed control and lag dynamics in MPE and GPE yield slower reactive current decay and slip recovery than in the reference. When the active current \(i_p\) recovers to 0.30~pu on the device base, the reactive current \(i_q\) is about 0.76~pu in MPE and 0.75~pu in GPE, compared with 0.60~pu in the reference (Fig.~\ref{fig:6}(d)). Through its explicit mapping to physical states, HNSDE learns the dynamics of active and reactive current regulation and the nonlinear coupling between motor slip and the magnitude \(|E_m|\) of the internal electromotive force. It thus reproduces both the time responses and the trajectories in state space.

\begin{figure}[!t]
  \centering
  \includegraphics[width=\columnwidth]{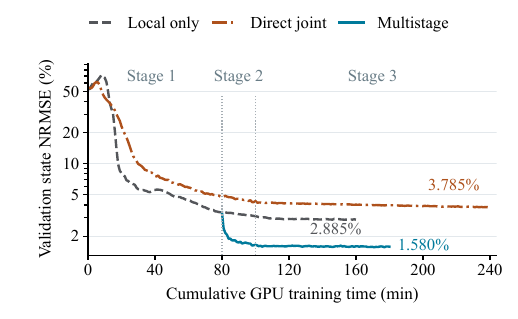}
  \caption{Closed-loop state errors versus training time for three learning strategies on the same Guangdong validation set.}
  \label{fig:8}
\end{figure}

To test the calibrated device models in independent physics-based simulations, we connect the Guangdong bus-74 generator model to an infinite bus and the bus-24 converter model to a separate grid (Fig.~\ref{fig:7}). The generator test clears the fault by line tripping at 60~ms, whereas the converter test restores the network at clearing after 100~ms. All methods use identical faults without refitting. Each device model and its new network jointly determine the terminal voltage in closed loop.

In the single-machine test, all three methods closely reproduce active power (Fig.~\ref{fig:7}(a)), yet their excitation responses differ (Fig.~\ref{fig:7}(b)). The simplified exciters in MPE and GPE deviate from the reference at the initial peak and during recovery. HNSDE tracks the rapid adjustment and subsequent oscillations of field voltage \(E_{\mathrm{fd}}\), with a 9-s RMSE of 0.00772~pu versus 0.0458~pu for MPE and 0.0409~pu for GPE.

In the converter test, terminal voltage falls to about 0.159~pu. As shown in Fig.~\ref{fig:7}(c) and (d), MPE and GPE overestimate the rate of active-power recovery and misrepresent reactive power after clearing. HNSDE yields 2-s active- and reactive-power RMSEs of 0.797~MW and 0.487~Mvar, respectively, compared with over 9.8~MW and 3.6~Mvar for both benchmarks.

Figs.~\ref{fig:6} and~\ref{fig:7} show that similar active-power responses can mask differences in internal regulation. The explicit mapping to physical states preserves the paths from internal controls to port power, allowing the resulting models to reproduce limiting and current regulation. During joint calibration, network power balance in \eqref{eq:7} determines the electrical interactions among devices. In a new grid, the learned device functions remain fixed, while the port characteristics and the new network equations jointly determine terminal voltage. Each model thus retains its internal control dynamics in independent closed-loop simulations without~refitting.

\subsection{Effect of Multistage Local--Global Learning}

To assess grid-wide supervision and staged optimization in joint calibration, we compare local-only training, direct joint optimization, and multistage local--global learning with identical HNSDE architectures and initialization (Fig.~\ref{fig:8}). We evaluate the mean closed-loop state NRMSE for 22 Guangdong validation faults over 0.1--1~s after clearing.

With local supervision alone, prescribed terminal voltages exclude feedback from device fitting errors through the network. Direct joint optimization uses the full objective from the outset. It accounts for this feedback but converges slowly because the local and grid-wide gradients differ markedly in scale and are difficult to balance early in training. Multistage local--global learning mitigates this conflict by progressively increasing the weight of grid-wide trajectories after local calibration. For the same final objective, multistage learning achieves a closed-loop state NRMSE of 1.580\% after 180~min of GPU training, whereas the error with direct joint optimization remains at 3.785\% after 240~min.

\section{Conclusion}
\label{sec:conclusion}

HNSDE enables coordinated cross-condition dynamic modeling by jointly calibrating heterogeneous device models coupled through the grid. The neural dynamic and port functions use physical states to preserve the interpretability of nonlinear device dynamics. Multistage local--global learning feeds trajectory errors from multiple buses back to each device via implicit power balance sensitivities. It mitigates conflicts between local and global objectives while calibrating coupled responses.

On the nine-bus prototype and the 83-bus Guangdong grid, the calibrated models accurately reproduce electromechanical states, bus voltages, and port powers for held-out faults. On the Guangdong grid, they also track rotor angles and voltages accurately under large shifts in generation and load, even when corridor power flow reverses. In the original Guangdong grid, the models reproduce generator excitation limiting, converter current regulation, and induction motor recovery. Without refitting, the generator and converter models also reproduce closed-loop fault responses in independent systems. Future work will extend joint calibration to noisy wide-area disturbance records with partially observed states.

\FloatBarrier

\section*{Acknowledgment}
The authors used large language models (LLMs) to help improve grammar, refine the language, and develop code. The authors take full responsibility for the content of the published~article.

\IEEEtriggeratref{18}

\end{document}